\documentclass[runningheads]{llncs}
\usepackage[T1]{fontenc}
\usepackage{newtxtext}       %
\usepackage[varvw]{newtxmath}       

\usepackage{orcidlink}
\usepackage{graphicx}
\usepackage{booktabs}
\usepackage{todonotes}
\usepackage{subcaption}
\usepackage{tabularx}
\usepackage{multirow}
\usepackage{hyperref}
\PassOptionsToPackage{hyphens}{url}\usepackage{hyperref}

\begin{document}
%
\title{Temporal Dynamics of Topical Relevance}
%
%

%
\author{J\"{u}ri Keller\inst{1} \orcidlink{0000-0002-9392-8646} \and
	Alisa Rieger\inst{2} \orcidlink{0000-0002-2274-1606} \and
	Timo Breuer\inst{1} \orcidlink{0000-0002-1765-2449} \and
	Ran	Yu\inst{2}\orcidlink{0000-0002-1619-3164} \and
	Stefan	Dietze\inst{2,3}\orcidlink{0009-0001-4364-9243} \and
	Philipp Schaer\inst{1} \orcidlink{0000-0002-8817-4632}
}

\authorrunning{J. Keller et al.}
%

\institute{TH Köln - University of Applied Sciences, Cologne, Germany \and
	GESIS - Leibniz Institute for the Social Sciences, Cologne, Germany \and
	Heinrich Heine University Düsseldorf, Düsseldorf, Germany}

\maketitle              
\begin{abstract}
	Information needs on dynamic topics, which require up-to-date answers, challenge information access systems. Static LLMs and search systems cannot keep pace with rapidly evolving information and relevance.
	Empirical evidence on temporal changes in relevance and how dynamic topics are handled by search engines is limited. We present a longitudinal study of human relevance assessments for web search results, retrieved for 20 dynamic and 10 stable topics at three points in time.
	We find that search engine result pages for dynamic topics change substantially more often than those for stable topics: after only one day, an average of 47.5\% of their results have been replaced.
	They also differ structurally, for example, only 27\% contain an AI Overview, compared with 73\% for stable topics.
	Human relevance assessments for dynamic topics are likewise less stable: 60\% of the assessed items change relevance grade at least once and show considerably lower inter-assessor agreement compared to static topics. 
	Finally, synthetic relevance assessments from three LLMs do not reproduce the temporal label changes observed on human assessors, even when the underlying web pages change. 
	Our findings show that relevance judgments for dynamic topics are often not temporally robust and that synthetic assessments do not capture this instability by default. Therefore, special care is required when assessing dynamic information needs.

\end{abstract}
%
%
%
%

\section{Introduction}\label{sec:introduction}

In web search, a document highly relevant today for queries like ``UK election results'' or ``Twitter CEO,'' might become entirely obsolete, or even misinformation, by tomorrow.
This dynamicity has long remained understudied in the field of Information Retrieval (IR).
Traditional TREC-style evaluations make the assumption that the relevance of a document to a retrieval topic remains stable over time~\cite{10.5555/1121636}.
Static test collections fail to capture two complementary dynamics of evolving information needs: existing documents may lose relevance as their information becomes outdated, while newly published documents may provide more current or complete information and thereby supersede earlier results. This makes it also inherently challenging to assess relevance in dynamic settings because relevance judgments may change as events evolve and annotations depend on assessors' knowledge of the topic, which is often limited when a topic emerges.

The need for temporally aware systems and evaluation is amplified by the rapid advancement of Large Language Models (LLMs) and Retrieval-Augmented Generation~(RAG), and their varied integration to information access systems \cite{piryani_temporal_2026,balog_rankers_2025}.
While in traditional web search, users could manually check the temporal relevance of a web page via the publication date, such indicators are missing in the decontextualized textual output provided by LLMs~\cite{shah_situating_2022}.
Moreover, LLMs can now internalize large amounts of static or historical information into their parametric memory, diminishing the need for retrieval for time-invariant queries (e.g., on historical events).
Thus, the value of ad-hoc retrieval and RAG might increasingly be concentrated on providing up-to-date and real-time information, bridging the LLM's knowledge cutoff.
%
Furthermore, modern test collection construction and widely used IR systems are increasingly relying on LLMs for synthetic relevance assessment~\cite{balog_rankers_2025,thomasLargeLanguageModels2024,faggioliPerspectivesLargeLanguage2023,DBLP:conf/sigir/ArabzadehC25a}.
However, LLMs were found to have a general temporal blind spot, and their parametric memory is inherently restricted by their pre-training cutoff date~\cite{zhu_your_2025,wallat_temporal_2024,DBLP:conf/emnlp/JainSA0JD23}.
This limitation presents particular challenges for assessing the relevance of time-sensitive information.

Empirical evidence on differences between dynamic and static information needs, 
in how they are handled by search engines, and in their temporal dynamics of relevance, is limited.
Developing dynamic test collections requires a deeper understanding of the unique characteristics of dynamic settings.
In this work, we aim to improve this understanding of dynamic topics -- formal representations of information needs (see Tab.~\ref{tab:topic-examples})-- and gain insights into the broader challenges of creating dynamic test collections, posing the following research question:

\begin{itemize}
	\item [\textbf{RQ1}] How do SERPs for dynamic topics differ from those for static topics, and how do they evolve over time?
	\item [\textbf{RQ2}] How stable are human relevance judgments for dynamic topics compared to those for static topics?
	\item [\textbf{RQ3}] Does the level of agreement between synthetic relevance labels and human relevance judgments differ between dynamic and static topics?
\end{itemize}

To approach these research questions, we conducted a longitudinal study over eight weeks covering 20 dynamic and 10 static topics. We collected daily search engine result pages (SERPs), the ranked web pages, and human relevance assessments at topic emergence (T1), one week later (T2), and two weeks later (T3). Additionally, we created synthetic relevance judgments with three LLMs.

We find that SERPs for dynamic topics are substantially more volatile and rank more recent web pages, while displaying AI Overviews less frequently. When unchanged pages are reassessed by humans, 59.6\% of dynamic-topic pages change the relevance label at least once, compared to 45.0\% for static topics. The inter-assessor agreement by human raters is also lower for dynamic topics and synthetic judgments generally agree less with human labels.
These findings highlight the need to align relevance assessment with retrieval time and to account for both assessor variability and the limited temporal sensitivity of LLM judges.

In summary, with this work, we make the following contributions:
(1) A longitudinal characterization of the structure and stability of web search results for dynamic and static topics;
(2) A study of human relevance assessments capturing in-time assessments for up to date search results and retrospective assessments for the initial results after one and two weeks;
(3) An evaluation of synthetic relevance labels created by three LLMs, analyzing their agreement with human assessments and their ability to reproduce observed relevance changes.


\section{Related Work}\label{sec:related-work}


\textbf{Web Content.}
The web is a highly dynamic information space, with new pages and content appearing and changing at astonishing and accelerating rates \cite{adar_web_2009,fetterly_largescale_2003,lorenz-spreen_accelerating_2019,holzmann_dawn_2016}.
This dynamic nature of the web comes with vulnerabilities that pose significant challenges for information access systems.
Information needs for which little information exists (data voids), which can be the case for instance for breaking news, can easily be exploited by actors who want to propagate problematic content, like misinformation~\cite{golebiewski_data_2019}.
Likewise, search engine optimization~(SEO) techniques can be used to manipulate the ranking of content, which can reduce the quality and reliability of search results, while search engine updates have noticeable, yet often short-lived, effects on SEO spam~\cite{DBLP:conf/ecir/BevendorffWPS24}.
More recently, generative engine optimization (GEO) has emerged which poses an even more problematic threat, due to the disappearance of information context signals, like source and publication date, that is already systematically exploited~\cite{wilson_fake_2026}.

\textbf{SERPs.}
Not only the content of the web, but also the tools to access that content and their interfaces change continuously. Most widely used search engines no longer provide merely a ranked list of web pages in response to a user query. Instead, they provide various features, such as \textit{AI overviews} and \textit{top stories}~\cite{oliveira_evolution_2023}.
While researchers have begun to map these features and investigate what triggers their appearance~\cite{mirandasantos_taxonomy_2026,mirandasantos_different_2026}, how they are applied specifically in the context of news-related queries has not yet been formally investigated.

\textbf{Search Behavior.}
When users engage with IR system, the dynamic nature of information is reflected in temporal shifts in their search intent, queries, and clicks~\cite{kulkarni_understanding_2011}.
To support temporal information needs, researchers have investigated approaches to model such temporal dynamics~\cite{DBLP:journals/tois/RadinskySDSTBH13}, classify temporal queries~\cite{metzler_improving_2009,zhang2010learning}, and enable time-sensitive query completion~\cite{shokouhi_timesensitive_2012}.
How users' evolving search intends are reflected in relevance assessments for dynamic topics, and how IR systems can support users in such scenarios, remains understudied.

\textbf{Relevance.}
When it comes to determining the topical relevance of a document for a query, \textit{novelty} has been shown to be one of the four key factors, along with topicality, understandability, and reliability~\cite{xu_relevance_2006,xu_relevance_2007}. Likewise, it is a determining factor for users' perceptions of the usefulness of a search result~\cite{DBLP:conf/chiir/JiangH0A17}.
Modern dataset construction increasingly relies on LLMs to synthetically assess relevance~\cite{thomasLargeLanguageModels2024,faggioliPerspectivesLargeLanguage2023,DBLP:conf/sigir/ArabzadehC25a}.
However, since LLMs' parametric memory is anchored to their pre-training cutoff date, the model cannot correctly distinguish between up-to-date and obsolete information~\cite{DBLP:conf/icml/DaiTR25,DBLP:conf/emnlp/ZhangC23,wallat_temporal_2024}.
This temporal blind spot introduces a temporal misalignment in relevance assessments for dynamic topics, which is problematic without countermeasures providing temporal context.


\textbf{Temporal Evaluation.}
Some test collections are designed for temporal evaluations. For example, NTCIR Temporalia~\cite{DBLP:conf/ntcir/JohoJBNY14,joho_building_2016} examines retrieval over queries with temporal intents and the TREC summarization track evaluates timely updates on developing events~\cite{DBLP:conf/trec/AslamDEMPS15}. Nevertheless, most modern IR systems are evaluated on static test collections such as TREC Deep Learning or BEIR~\cite{DBLP:journals/corr/abs-2003-07820,thakurBEIRHeterogeneousBenchmark2021}.
These collections abstract the temporal dimension and systems are trained and tested on a frozen corpus with static relevance judgments. This creates a dangerous blind spot, especially with the advancement of RAG systems were a model’s parametric memory may conflict with retrieved information, or an outdated worldview may be reinforced by the retrieval of stale information~\cite{DBLP:conf/emnlp/ChenZC22,DBLP:conf/acl/OuyangPCYLLL25}.
Despite recent advances in temporal language models and RAG approaches that improve performance of temporal question answering, Piryani et al.~\cite{piryani_its_2026a} found that answer drift, temporal uncertainty, and limited temporal granularity still pose substantial issues.
Motivated by these concerns, there are growing efforts to maintain and update test collections over time~\cite{soboroff_dynamic_2006,tonon_poolingbased_2015,gonzalez-saez_evaluation_2021}, to investigate system effectiveness in dynamic environments~\cite{joho_building_2016,gonzalezsaez_continuous_2023,alkhalifa_longeval_2023,alkhalifa_longeval_2024,bar-Ilan_criteria_2002,jensen_repeatable_2007}, or to incorporate temporal change to the evaluation environment for more realistic assessments~\cite{keller_evaluation_2024}.


In this work, we address the need for a test collection that includes web pages retrieved for queries on dynamic topics at different points in time. By means of human and synthetic relevance labels, we foster a deeper understanding of relevance in dynamic settings and shed light on challenges involved in creating such dynamic test collections.




\section{Method}\label{sec:method}

\begin{figure}[t]
	\includegraphics[width=\textwidth]{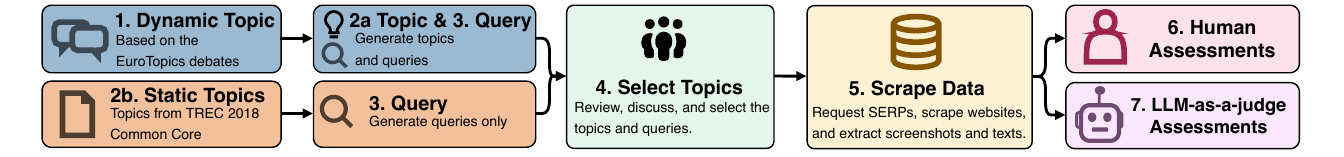}
	\caption{Overview of the main steps in the dataset acquisition pipeline.} \label{fig:pipeline}
\end{figure}

\textbf{Dataset.} We created a novel dataset that is currently under review, containing daily snapshots of a web search setting from July 28 till September 15, 2026. Unlike traditional static test collections, it is designed specifically to capture the longitudinal evolution of search results and web page content for static and dynamic topics.
Fig.~\ref{fig:pipeline} illustrates the seven main steps in the dataset construction process:
\textbf{(1)}~A group of three authors discussed and selected candidates for \textbf{dynamic topics} from euro|topics~\cite{_european_2026}, a European press review platform that aggregates and summarizes current geopolitical, economic, and social news into \textit{debates}. Their curation ensures high-quality, internationally relevant representations of emerging real-world information needs.
\textbf{(2a)}~These debates were synthetically formalized into standardized TREC-style retrieval topics (comprising a Title, Description, and Narrative), simulating the behavior of a user who developed a specific information need after reading a news debate~\cite{DBLP:conf/sigir/KellerFEHBLS26}.\footnote{LLM: \texttt{Qwen3.5-122B-A10B}, topic and query prompts: \url{https://github.com/irgroup/ECIR27-dynamic-relevance/tree/main/data/prompt}}
\textbf{(2b)}~As \textbf{static topics}, we selected 10 established topics from TREC 2018 Common Core because they cover the news domain, are established in the community, and were created by highly trained assessors~\cite{DBLP:conf/trec/SoboroffHH18}. We manually filtered for non-temporal, static information needs and excluded overly US-centric topics to align with the dynamic topics and annotator locations.
\textbf{(3)}~Based on the topic, five search queries were synthetically generated, mimicking current search practices with expressive queries.
\textbf{(4)}~The dynamic candidate topics and queries were discussed by the authors, eventually edited, and selected by majority vote for inclusion, considering whether they promised dynamicity in the future\footnote{As noted by Kulkarni et al.~\cite{kulkarni_understanding_2011}, predicting topic dynamicity is challenging, but we relied on our best judgment.}, referenced at least 3 international articles, and were specific enough so that not all web pages would be relevant. In total, we selected 20 of 118 candidate topics for inclusion.\footnote{Topics: \url{https://github.com/irgroup/ECIR27-dynamic-relevance/tree/main/data}}
\textbf{(5)}~All queries are issued to Google Search, through the SerpAPI~\cite{_serpapi_a} service and the first SERP is collected, including the ranked web pages (ten blue links), AI Overviews with sources, and news stories. All referenced web pages were scraped.
\textbf{(6)}~On the same day, we collected human \textbf{relevance assessments} for the web pages of the first SERP of one manually selected query per topic from three crowdworkers, recruited via Prolific (for details, see \textit{Relevance Assessment Collection} below).
\textbf{(7)}~Additionally, we created synthetic relevance labels with three open-weight LLMs using the \texttt{-DNA-} prompt that utilizes the full topic as reference~\cite{thomasLargeLanguageModels2024}, using \texttt{GPT-OSS-120B} (GPT)~\cite{DBLP:journals/corr/abs-2508-10925}, \texttt{Qwen3.8-2.4t-a95b} (Qwen)~\cite{DBLP:journals/corr/abs-2608-30320}, and \texttt{Llama-3.3-70B-Instruct} (Llama)~\cite{DBLP:journals/corr/abs-2407-21783} with the temperature and top-p values recommended by the authors.

\begin{figure}[t]
	\includegraphics[width=\textwidth]{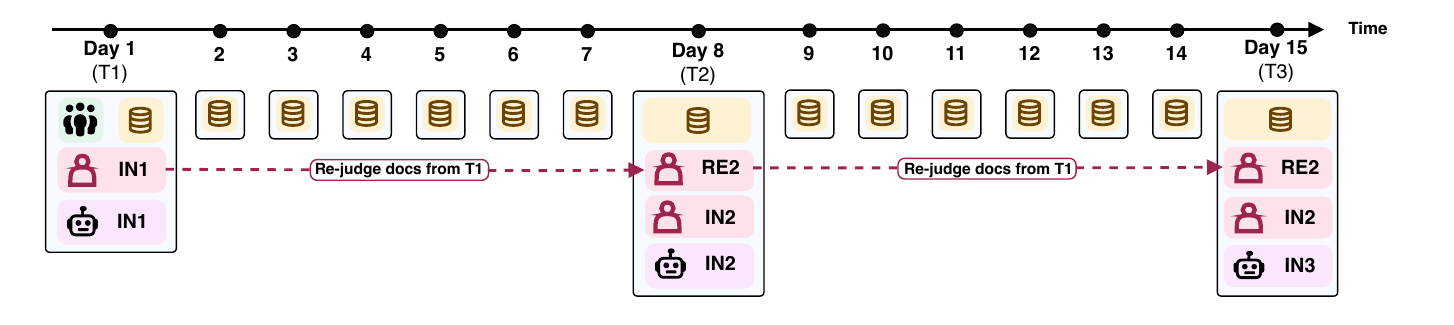}
	\caption{Assessment timeline for one example topic. The newest data is acquired every day and assessed every week at T1, T2 and T3 (IN). Additional the websites from T1 are re-assessed (RE) and synthetic relevance judgments are created.} \label{fig:pipeline-examples}
\end{figure}

Step 6 was repeated for the same web pages, one week later, at T2, and two weeks later, at T3 to collect Repeated Assessments \textbf{(RE)}.
We do not collect repeated LLM assessments, as this would only measure model consistency.
Step 5 was repeated every day, and at T2 and T3, we also repeated step 6 (for the same query but updated SERP), and 7 to collect human and LLM In-time Assessments \textbf{(IN)} for the new and updated web pages (see Fig.~\ref{fig:pipeline-examples}).
%


\begin{table}[t]
	\centering

	\caption{Examples of a static ({TREC} Common Core) and a dynamic topic (ours).} 
	\label{tab:topic-examples}
	\scriptsize
	\begin{tabularx}{\linewidth}{@{}lX@{}}
		\toprule
		\multicolumn{2}{c}{\textbf{Static Topic}}                                                                                                                                  \\
		\midrule
		\textbf{Title}       & Black Bear Attacks                                                                                                                                  \\

		\textbf{Description} &
		A relevant document would discuss the frequency of vicious black bear attacks worldwide and the possible causes for this savage behavior.                                  \\

		\textbf{Narrative}   &
		It has been reported that food or cosmetics sometimes attract hungry black bears, causing them to viciously attack humans. Relevant documents would include [...]          \\
		\midrule
		\multicolumn{2}{c}{\textbf{Dynamic Topic}}                                                                                                                                 \\
		\midrule
		\textbf{Title}       & France Spain Wildfire Updates                                                                                                                       \\

		\textbf{Description} &
		What are the latest developments regarding evacuation numbers and containment efforts for the wildfires in France and Spain?                                               \\

		\textbf{Narrative}   &
		Relevant documents must provide factual updates on the active wildfires in France or Spain, specifically detailing the containment status or new government response [...] \\
		\bottomrule
	\end{tabularx}

\end{table}

\textbf{Topic scope.} We analyze the Euro|Topics debate tags related to the dynamic topics by prompting Claude Opus 5 to classify the static topics with the same tag vocabulary. The assigned tags overlap only weakly, sharing 15 of 78 keywords. The most prevalent tags of the dynamic topics are geopolitical and conflict-related: 65\% International Relations, 60\% Crises and War, and 50\% U.S. The static topics instead concentrate on thematic, largely apolitical domains: 60\% Science and Research: 40\% Health and Medicine, and 30\% Society. While the automatic assignment is only indicative the direction of the difference is unambiguous, in that the dynamic topic set is event-driven and concentrated on an ongoing conflict cycle, while the static topics represents stable, recurring information needs.

\textbf{Relevance Assessment Collection.}
We collected relevance labels on an ordinal scale as not relevant (0), relevant (1), and highly relevant (2). For each query-document pair, the final label was determined by the median of three independent assessments.
We hired assessors through Prolific~\cite{_prolific_2026} who were at least 18 years old, spoke fluent English, and reported to live in one of the 31 European countries Euro|Topics serves\footnote{Russia was excluded due to ongoing sanctions.}. To control for learning and memorization effects, each participant was only allowed to participate once.
The procedure to collect these assessments was approved by the ethics committee of our institution and consisted of the following steps: participants were asked to (1) answer three training questions with detailed feedback on the selected and correct answer, (2) rate the relevance of all linked web pages, one at a time in a randomized order (up to 25), and (3) provide feedback on the task (optional). To be included in our analysis, assessors had to pass two attention checks in which they were instructed which answer option to choose.
After excluding assessors who did not pass the attention checks, 376 assessors remained that were on average 33 years old (18 to 70).
29\% of the assessors' current residence is the UK followed by Poland (19\%) and Spain (11\%). The average workload per task was 22 min. of which they spend on average 6 min. on the training and introductions. We aimed for average pay per hour of £11 but due to the high variability in task size and completion time (3.2 to 55.1 minutes) the actual average reward was £9.25.


\textbf{Measures.}
To gain insights into differences between dynamic and static topics,
we measure the following properties:

\begin{itemize}
	\item (RQ1) \textbf{Document Popularity} measured by the Tranco rank~\cite{pochat_tranco_2019}.
	\item (RQ1) \textbf{Ranking~Similarity} between the initial and an evolved SERP, measured by Rank-Biased Overlap (RBO)~\cite{DBLP:journals/tois/WebberMZ10}.
	\item (RQ2) \textbf{Inter-Assessor Agreement} between the three relevance judgments collected per document, measured by ordinal Krippendorff's $\alpha$~\cite{krippendorff1989content}; 
	\item (RQ2) \textbf{Relevance Stability} between labels collected at different points in time (RE), measured by quadratically weighted Cohen's $\kappa$~\cite{doi:10.1177/001316446002000104}; 
	\item (RQ2) \textbf{Retrieval Effectiveness} of the web pages ranked on the SERP, measured by Rank-Biased Precision~(RBP)~\cite{DBLP:journals/tois/MoffatZ08}.
	\item (RQ3) \textbf{Human-Synthetic Agreement} between IN labels created by humans and LLMs is also measured by quadratically weighted Cohen's $\kappa$;
	\item (RQ3) \textbf{Label Positivity} given by the fraction of documents judged relevant.
\end{itemize}
\section{Results}\label{sec:results}
With the broader objective of this work being to improve the understanding of dynamic search scenarios, and to gain initial insights into challenges towards building dynamic test collections, our research questions are exploratory in nature.
We therefore rely on descriptive statistics to investigate the trends present in our data, rather than testing formal hypotheses.


\textbf{RQ1: Structural differences of SERPs.}
We analyze and compare the search setting (SERPs, page popularity, ranking similarity) for dynamic and static topics, considering all five queries, over the two weeks following T1. For static topics, we considered the two weeks following T1 of the first dynamic topics in this analysis.

\textbf{\textit{SERPs:}}~The descriptive statistics for the SERPs and websites retrieved for static and dynamic topics show substantial differences (see Tab.~\ref{tab:result-stats}).
On average, static queries returned more than twice the total number of results compared to the dynamic topics (13.35 M vs. 5.15 M).  58\% of the websites on the first result page for dynamic topics contained a timestamp and they were substantially more recent, with an average age of 82 days compared to 1163 days for the static topics, that contained timestamp in only 35\% of the cases. While 96\% of static topic SERPs contained an AI overview, only 18\% of the SERPs for dynamic queries have an AI overview, which often appeared only after one week.

\textbf{\textit{Document Popularity:}} For the dynamic topics,  substantially more popular domains are ranked compared to the static topics as indicated by the per query geometric mean of the Tranco rank (310 vs. 2115). For the dynamic topics 97\% of the web pages were covered while for the static ones only 86\%. These scores are mostly stable over the analyzed 15 days.

\begin{figure}[t]
	\includegraphics[width=\textwidth]{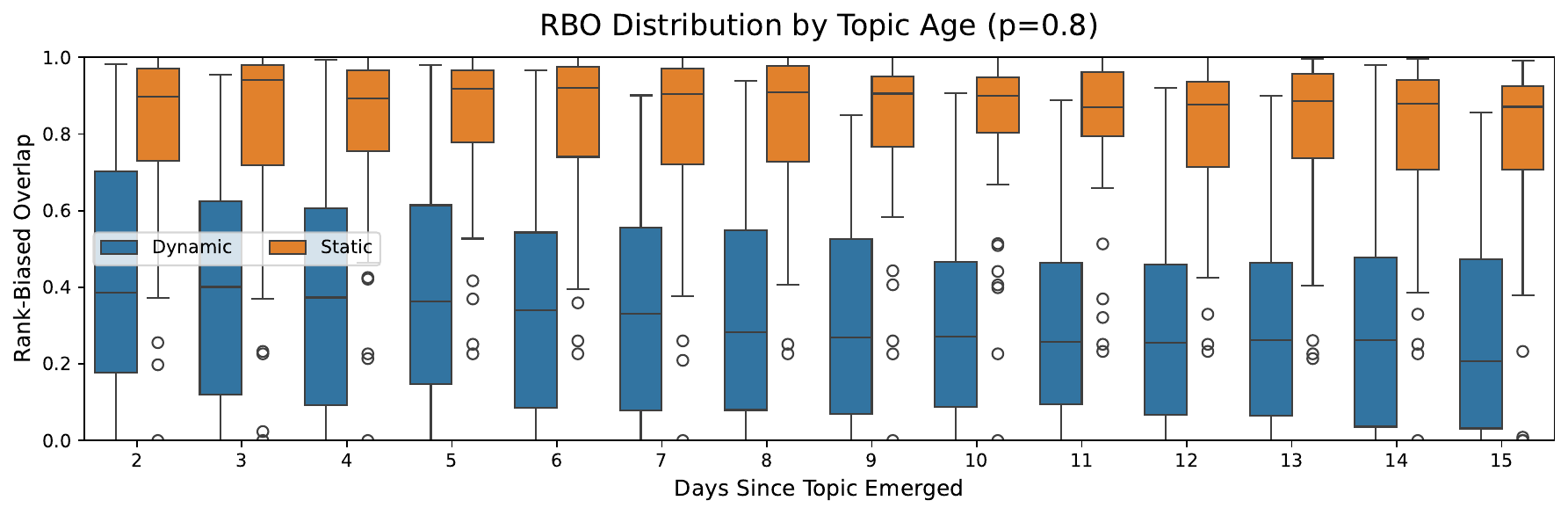}
	\caption{Daily SERP similarity to the initial ranking by days since topic emergence.} \label{fig:rbo}
\end{figure}

\textbf{\textit{Ranking Similarity:}}
~Dynamic and static topic types show declines in RBO over two weeks in comparison to the initial ranking at T1, but clearly differ in their mean RBO values, with rankings for the static topics being much more stable (see Fig.~\ref{fig:rbo}).
While the average RBO for static topics drops to 0.9 one day after T1, and decreases only to 0.85 after two weeks, the one for dynamic topics directly drops to 0.4, and degrades further to 0.2. However, we observed considerable variance across queries, which was higher for dynamic topics.

\begin{table}[t]
	\centering
	\caption{Differences between SERPs retrieved for static and dynamic topics.}
	\label{tab:result-stats}
	\setlength{\tabcolsep}{6pt}
	\resizebox{\textwidth}{!}{%
		\begin{tabular}{lrrrrrr}
			\toprule
			        & \textbf{\shortstack{Mean \\Doc. Age}}
			        & \textbf{Dated}
			        & \textbf{\shortstack{Mean \\Num. Docs}}
			        & \textbf{\shortstack{AI\\Overviews}}
			        & \textbf{\shortstack{News\\Banner}}
			        & \textbf{\shortstack{Mean\\Popularity}}                                       \\
			\midrule
			Dynamic & 82 Days                                & 58\% & 5.15 M  & 18\% & 25\% & 310  \\
			Static  & 1163 Days                              & 35\% & 13.35 M & 96\% & 0\%  & 2115 \\
			\bottomrule
		\end{tabular}%
	}
\end{table}

\textbf{RQ2: Temporal dynamics of human relevance judgments.} 
To address the second research question, we analyze inter-assessor agreement, relevance stability, and retrieval effectiveness.

\begin{figure}[t]
	\centering
	\begin{minipage}[t]{.48\textwidth}
		\centering
		\includegraphics[width=0.9\linewidth]{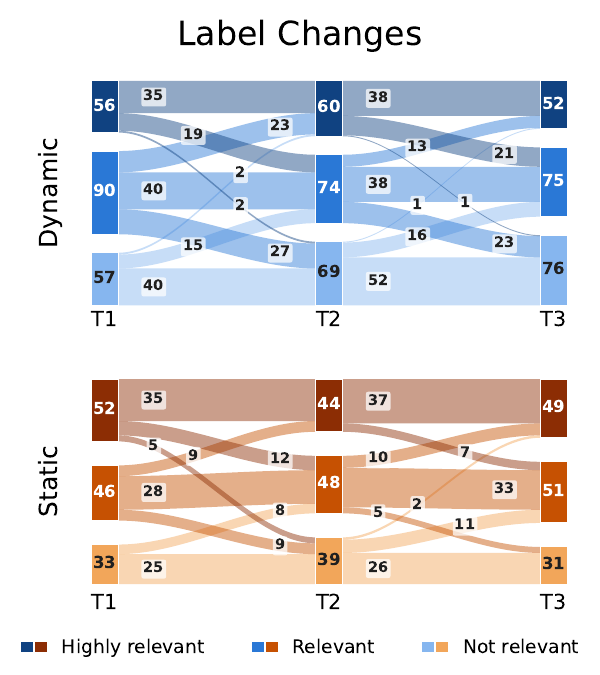}
		\caption{Changes in relevance labels across topic types and snapshots.}
		\label{fig:label-change-sankey}
	\end{minipage}\hfill
	\begin{minipage}[t]{.49\textwidth}
		\centering
		\includegraphics[width=\linewidth]{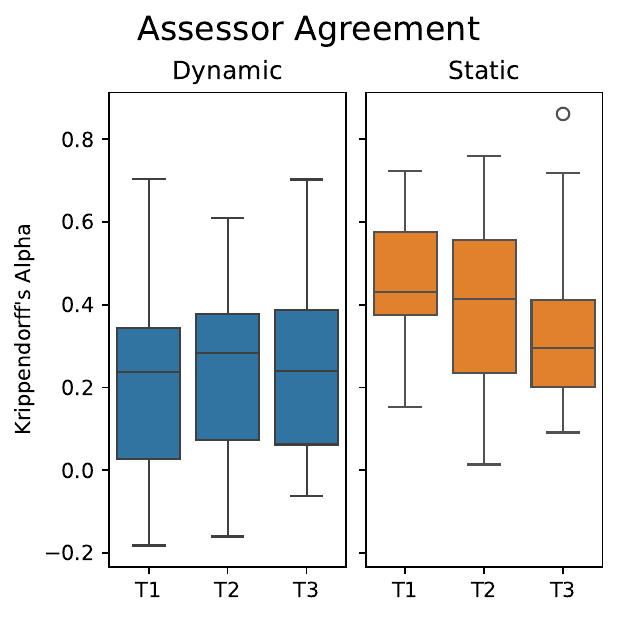}
		\caption{Per-topic Krippendorff's alpha agreement across snapshots.}
		\label{fig:krippendorff}
	\end{minipage}
\end{figure}




\textit{\textbf{Relevance Stability:}} The agreement between T1 and adjacent RE snapshots, measured by Cohen's $\kappa$, is 0.587 between T1 and T2 and 0.682 between T2 and T3 for dynamic topics and 0.652 and 0.746 correspondingly for static topics. Agreement over the complete two-week interval is also lower for dynamic topics (0.597 vs. 0.681).
We also explored label changes between the three snapshots in more detail, findings that 59.6\% of the dynamic-topic web pages change their aggregated relevance grade at least once, compared to 45.0\% of the static-topic web pages.
The vast majority of these label changes occur between adjacent relevance grades (96.3\% for static and 91.0\% for dynamic topics). Only 6 dynamic and 7 static transitions move directly between not relevant and highly relevant. Fig.~\ref{fig:label-change-sankey} shows the corresponding label trajectories for both topic types.



\textbf{\textit{Inter-Assessor Agreement:}} In addition to the stability of the aggregated labels, we analyze agreement among the three assessors within each snapshot using ordinal Krippendorff's $\alpha$. Since different assessors are used across snapshots, our analysis measures how well the aggregated relevance labels can be reproduced after some time rather than the consistency of individual assessors. When pooling all available judgments across all topics but within snapshot and topic type, dynamic topics show a considerably lower inter-assessor agreement by Krippendorff's $\alpha$. For dynamic topics, it changes from 0.272 at T1 to 0.341 at T2 to 0.337 at T3 and for static topics from 0.501 to 0.458 and 0.429 respectively. Thus, inter-assessor agreement remains mostly stable across snapshots. In particular, the agreement for dynamic topics is nearly identical at T2 and T3.
The per-topic $\alpha$ values vary considerably within both topic types, as shown in Fig.~\ref{fig:krippendorff}.
For the IN assessments, for which only changed and new web pages were judged, the overall Krippendorff's $\alpha$ agreement per snapshot increases for the dynamic topic class, from 0.265 at T1 to 0.359 at T2 and 0.429 at T3, and for the static topic class the $\alpha$ is 0.501, 0.555, and 0.408, respectively. For the dynamic topics, the agreement improves as the topic matures, while the static topics do not show such a pattern.


\begin{figure}[t]
	\centering
	\begin{minipage}[t]{.45\textwidth}
		\vspace{0pt}
		\centering
		\includegraphics[width=\linewidth]{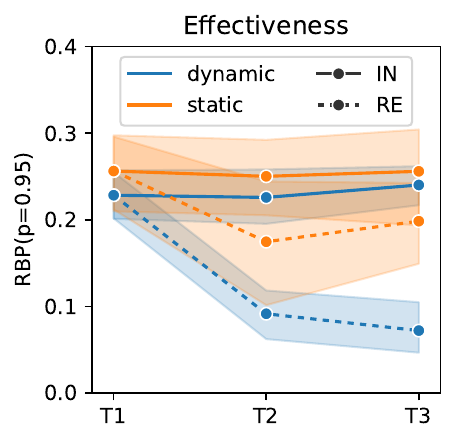}
		\caption{Effectiveness measured by RBP with $p=0.95$ across the three snapshots and qrel types.}
		\label{fig:effectiveness}
	\end{minipage}\hfill
	\begin{minipage}[t]{.49\textwidth}
		\vspace{0pt}
		\captionof{table}{LLM responses to human relevance label changes. Same and opposite indicate whether the direction of the LLM label change agrees with or opposes the direction of the human label change. Percentages are calculated over 65 dynamic-topic and 40 static-topic transitions.}
		\label{tab:llm-change-agreement}
		\centering
		\small
		\begin{tabular}{llrr}

			\toprule
			                                                           & \textbf{Model} & \textbf{Same} & \textbf{Opposite} \\
			\midrule
			\multirow{3}{*}{\rotatebox[origin=c]{90}{\textbf{Dyn.}}}   & GPT            & 4.6\%         & 10.8\%            \\
			                                                           & Llama          & 6.2\%         & 6.2\%             \\
			                                                           & Qwen           & 10.8\%        & 6.2\%             \\
			\midrule
			\multirow{3}{*}{\rotatebox[origin=c]{90}{\textbf{Static}}} & GPT            & 7.5\%         & 7.5\%             \\
			                                                           & Llama          & 0.0\%         & 0.0\%             \\
			                                                           & Qwen           & 5.0\%         & 5.0\%             \\
			\bottomrule
		\end{tabular}
	\end{minipage}
\end{figure}





\textbf{\textit{Retrieval Effectiveness:}} We assess the influence of the temporal changes in ranking on the retrieval effectiveness, finding that the effectiveness remains stable over time for both topic types considering the IN labels (see Fig.~\ref{fig:effectiveness})
Static topics exhibit a slightly higher effectiveness compared to the dynamic topics. Considering the RE labels, the effectiveness deteriorates for both topic types, but particularly for the dynamic topics.


\textbf{RQ3: Human and synthetic relevance judgments.}
To address the third research question,
we compare the synthetic labels of the LLMs with the aggregated human labels for all IN snapshots, considering differences in inter-assessor agreement, human-synthetic agreement, and label positivity.

\begin{table}[t]
	\centering
	\begin{minipage}[t]{0.5\textwidth}
		\centering
		\caption{IN assessment positivity and agreement between LLM and human for dynamic and static topics.}
		\label{tab:synthetic-agreement}
		\small
		\resizebox{\linewidth}{!}{%
			\begin{tabular}{ll ccc ccc}
				\toprule
				                                                            &          & \multicolumn{3}{c}{\textbf{Cohen's \(\kappa\)}} & \multicolumn{3}{c}{\textbf{Positivity}}                                                                 \\
				\cmidrule(lr){3-5} \cmidrule(lr){6-8}
				                   {}                       & Assessor
				                                                            & T1       & T2                                              & T3
				                                                            & T1       & T2                                              & T3                                                                                                      \\
				\midrule
				\multirow{4}{*}{\rotatebox[origin=c]{90}{\textbf{Dynamic}}} & Human    & --                                              & --                                      & --            & .714          & \textbf{.632} & \textbf{.667} \\
				                                                            & Llama    & .401                                            & .334                                    & .340          & .774          & .789          & .793          \\
				                                                            & GPT      & \textbf{.520}                                   & \textbf{.568}                           & \textbf{.525} & \textbf{.650} & .665          & .713          \\
				                                                            & Qwen     & .515                                            & .515                                    & .520          & .760          & .757          & .793          \\
				\midrule
				\multirow{4}{*}{\rotatebox[origin=c]{90}{\textbf{Static}}}  & Human    & --                                              & --                                      & --            & \textbf{.750} & .719          & .746          \\
				                                                            & Llama    & .529                                            & .441                                    & .514          & .828          & .799          & .817          \\
				                                                            & GPT      & .591                                            & \textbf{.514}                           & .546          & .758          & \textbf{.698} & \textbf{.738} \\
				                                                            & Qwen     & \textbf{.604}                                   & .491                                    & \textbf{.547} & .781          & .748          & .794          \\
				\bottomrule
			\end{tabular}%
		}
	\end{minipage}
	\hfill
	\begin{minipage}[t]{0.45\textwidth}
		\centering
		\caption{Inter-assessor agreement (Krippendorff's $\alpha$).}
		\label{tab:krippendorff-agreement}
		\small
		\resizebox{\linewidth}{!}{%
			\begin{tabular}{ll c c c}
				\toprule
				                                  & \textbf{Assessor} & \textbf{T1} & \textbf{T2} & \textbf{T3} \\
				\midrule
				\multirow{2}{*}{\textbf{Dynamic}} & Human             & .264        & .349        & .424        \\
				                                  & LLM               & .642        & .630        & .642        \\
				\midrule
				\multirow{2}{*}{\textbf{Static}}  & Human             & .492        & .555        & .408        \\
				                                  & LLM               & .771        & .822        & .713        \\
				\bottomrule
			\end{tabular}%
		}
	\end{minipage}
\end{table}


\textbf{\textit{Inter-Assessor Agreement Differences: }} We observe consistently higher agreement across the LLMs compared to the human assessors as shown in Tab.~\ref{tab:krippendorff-agreement}. The LLM agreement is also lower for dynamic topics at every snapshot compared to static topics, while the human agreement on dynamic topics is lower only at T1 and T2, but slightly higher at T3 compared to static topics.
Furthermore, the agreement among LLMs is more stable over time compared to the agreement among human judges, which increases for dynamic topics.

\textit{\textbf{Human-Synthetic Agreement:}}
Synthetic labels for dynamic topics generally agree less with human labels than for the static topics, in seven out of the nine comparisons (see Tab.~\ref{tab:synthetic-agreement}). Only \texttt{GPT} and \texttt{Qwen} achieve a slightly higher agreement for dynamic topics at T2. Across snapshots, the results show no consistent temporal trend.
We also explored human-synthetic agreement specifically in label changes for updated web pages.
While human labels change for 56 of 113 web pages for dynamic topics and 33 of 90 web pages for static topics, LLM labels changed considerably less. For dynamic topics, the label changes are 14.2\% for \texttt{Llama}, 20.4\% for \texttt{GPT}, and 15.9\% for \texttt{Qwen}, and for the static topics, 4.4\%, 15.6\%, and 15.6\% respectively.
We also examined how well the label changes of LLMs agree with the humans' changes (see Tab.~\ref{tab:llm-change-agreement}).
In most cases, the LLM judgment remained unchanged when humans change: this applies to between 83.1\% and 87.7\% of dynamic-topic transitions and between 82.5\% and 100.0\% of static-topic transitions. Same-direction changes account for only 10.8\% of the transitions at most and opposite-direction changes are sometimes as frequent as, or even more frequent than, same-direction changes.



\textbf{\textit{Label Positivity:}} We observed mostly lower positivity of labels for dynamic than static topics (see Tab.~\ref{tab:synthetic-agreement}).
Human assessors only judged the fewest websites relevant at T1 for static topics and at T2 and T3 for dynamic topics and the differences are small.
\texttt{Llama} assigns the most websites relevant labels at every snapshot, whereas \texttt{GPT} most closely matches the human positivity.  
Positivity remains mostly consistent over time.
\section{Discussion and Conclusion}\label{sec:discussion}


Investigating structural differences of SERPs (RQ1), we observed \textbf{substantially different and more volatile SERPs} for dynamic compared to static topics.
Specifically, we observed more recent and timestamped content from more popular domains, as well as news-specific SERP compositions, featuring more news banners and fewer AI overviews for dynamic topics.
These observations suggest that special safeguards are applied to queries on dynamic topics with high societal relevance, such as news.
This complements recent findings~\cite{mirandasantos_different_2026}, demonstrating that in addition to query intent, recency requirements and/or societal relevance of an information need influence SERP compositions.

Over time, we saw a stronger decline in ranking similarity for dynamic topics, indicating a high volatility of results as an event unfolds.
We also observed variations across dynamic topics and queries, suggesting that variances cannot be attributed to topic dynamicity alone.
For static, as well as dynamic topics, the domain popularity and average web page age remained relatively stable over time, showing that search engines replace and reorder websites from similar sources.
Consequently, \textbf{retrieval evaluations relying on static topics only may underestimate the temporal volatility of operational search}.

Exploring the temporal dynamics of human relevance judgments (RQ2), we learned that \textbf{assessing topical relevance for dynamic topics is particularly challenging.}
Despite the provided guidance and training, inter-assessor agreement was generally low, with consistently lower relevance stability over time for dynamic than static topics.
Our findings thus extend previous observations on the subjectivity of topical relevance labels~\cite{DBLP:journals/ipm/SchamberEN90,DBLP:journals/ipm/Voorhees00a}, suggesting that the evolving interpretation of a dynamic information need further increase this ambiguity.
However, agreement does not systematically change over the two weeks which may indicate that dynamic topics do not become more or less difficult to assess over time.
Considering the relevance labels, we observed more frequent changes for dynamic than for static topics. Yet, these changes appear mostly among adjacent labels and complete flips are unlikely, causing only moderate drifts in the relevance labels over time. Nevertheless, when constructing dynamic test collections, \textbf{judgments collected at a specific point in time may not be interchangeable with retrospective judgments}.
The necessity to temporally align assessment and retrieval is further emphasized by our observations on ranking effectiveness: effectiveness remains stable over time when considering the documents ranked and judged in time, but declines when relying only on the initially judged web pages.
Overall, these results confirm that building dynamic test collections requires special care, with human, in-time relevance labels.

Comparing human and synthetic relevance judgments (RQ3), we conclude that \textbf{dynamic information needs challenge LLM-as-a-judge approaches.}
Synthetic judgments generally agree less with human judgments for dynamic topics, indicating that temporal relevance is particularly difficult to judge for LLMs.
When human labels for updated web pages changed, LLM labels mostly remained the same. For unchanged web pages, a fixed model has no access to the evolving external context that likely caused human labels to change.
Consistent with previous findings~\cite{DBLP:conf/sigir/FrobePSM0PH25}, agreement was substantially higher among LLMs than among human assessors.
However, high agreement between LLMs may indicate similar model behavior rather than label validity, especially in a dynamic context where LLMs lack the required temporal and situational awareness.
Overall, our findings underline that synthetic relevance judgments from \textit{out of the box} LLMs should not be relied on for dynamic test collections. 

\textbf{Limitations and Future Work.}
We chose an exploratory study design, relying on descriptive comparisons to gain valuable initial insights. However, our observations should be further complemented through future research employing confirmatory study designs to enable more robust conclusions.
The sample, 20 dynamic and 10 static topics and relevance assessments for one query per topic, is rather small, and future work should consider larger topic sets.
With the resources available for this study, we further had to limit the scope of relevance assessments to two weeks, and three assessors per topic. Future works should consider longer time periods and expert relevance assessors to better distinguish between temporal dynamics and assessor effects. Additionally, expanding the scope of documents will allow for a more comprehensive investigation of differences between LLM and human assessments.
In this study, we only used one established prompt to create the synthetic relevance labels. Future work should investigate wether temporal and contextual grounding of LLM-as-a-judge approaches can improve synthetic relevance judgments in dynamic settings.



\textbf{Conclusion.} 
To improve the understanding of temporal dynamics in web search and challenges of building dynamic test-collections, we conducted a longitudinal web search scraping and relevance assessment study, monitoring dynamic news, as well as static topics over a time span of multiple weeks.
We identified unique characteristics in SERP composition and volatility of dynamic topics, underlining the unique requirements for test collections and evaluation approaches.
Our findings on temporal dynamics of topical relevance suggest a need for temporal alignment of retrieval and assessment, and indicate that LLM-as-a-judge scenarios do not yield reliable relevance labels in such dynamic settings. 

With this work, we progress toward IR systems that can better handle the dynamic nature of information and accelerating growth of web content. A capability that is urgently needed, as online information ecosystems are threatened by the rising prevalence of content of uncertain credibility.



%
%
%
\bibliographystyle{splncs04}
\bibliography{bib}
\end{document}